\documentclass[11pt]{article}
\usepackage[margin=1in]{geometry}
\usepackage{amsmath,amssymb,amsthm}
\usepackage{booktabs,array}
\usepackage[round,authoryear]{natbib}
\usepackage{graphicx}
\usepackage{enumitem}
\usepackage{microtype}
\usepackage[hidelinks]{hyperref}
\usepackage{url}
\setlist{nosep}
\newtheorem{theorem}{Theorem}
\newtheorem{proposition}{Proposition}
\newtheorem{corollary}{Corollary}
\newtheorem{assumption}{Assumption}
\theoremstyle{remark}\newtheorem{remark}{Remark}

\newcommand{\E}{\mathrm{E}}
\newcommand{\Prob}{\mathrm{P}}

\newcommand{\dd}{\mathrm{d}}
\newcommand{\eps}{\varepsilon}

\title{Correcting Mortality Bias in Population Health Comparisons}
\author{Onil Boussim\\[2pt]
\small Department of Economics, California Polytechnic State University, oboussim@calpoly.edu}
\date{}

\begin{document}
\maketitle

\begin{abstract}
\noindent Health surveys interview survivors, and mortality is selective with respect to health. Comparisons of health across populations with different mortality therefore compare differently selected samples. Every correction requires an assumption about how survival depended on health: existing approaches ignore selection, assign fixed values to the dead, or deliver bounds that are too wide to order populations. I propose a correction that requires only the survey, life tables, and a published hazard ratio for the health measure. Survival is modelled as a threshold-crossing selection equation in which cumulative mortality risk is the product of a function of the individual's health rank, common to all populations, and a population level identified from life tables. The restriction applies to cumulative survival only, so that hazards may vary over the life course, and it is stated in ranks, so that the selection model is invariant to monotone transformations of the health measure. In simulations that vary mortality and the strength, shape and functional form of selection, the correction almost always beat main alternatives in mean square errors and regrets. In an application to older adults across United States states, the correction leaves state rankings mostly unchanged but widens the gap between low- and high-survival states.
\end{abstract}

\noindent\textit{Keywords:} Mortality selection; Sample selection; Health inequality; Life tables; Survey data; Partial identification

%=====================================================================
\section{Introduction}\label{sec:intro}
%=====================================================================

Health comparisons across regions routinely inform policy \citep{usbod2018,mokdad2024}, but surveys observe only survivors. In 2022, US life-table survival from age 20 to ages 65--69 ranged from 0.69 in the District of Columbia and 0.74 in Mississippi to 0.86 in Minnesota and New Hampshire. If the deceased were less healthy, survey comparisons understate poor health, especially in high-mortality populations.

Mortality selection is a sample selection problem \citep{heckman1979,manski1989}. Without linkage, every correction requires assumptions about survival conditional on health. Existing approaches either ignore selection, reweight demographic groups, impute health to the dead \citep{petrie2011,kanbur2007,lefebvre2013}, or report bounds \citep{manski1989,lee2009,boussim2026}. Linked-data methods estimate survival weights or joint health--mortality models \citep{baeten2013,heiss2011}; decomposition methods separate morbidity and mortality without imputing later health \citep{allanson2021}. Linkage typically begins after decades of selection. The importance of mortality selection remains debated \citep{beckett2000,noymer2001,beckettelliott2001,baeten2013,zajacova2013}.

I propose a threshold-crossing correction in which cumulative mortality risk is the product of a common function of health rank and a population-specific level. The specification is a complementary log--log selection model \citep{cox1972,prentice1978}, motivated by health depreciation \citep{grossman1972}. It restricts cumulative survival rather than age-specific hazards, is invariant to monotone transformations of health, and uses life tables and a published hazard ratio to identify the latent distribution. It nests demographic reweighting and approaches frailest-survivor imputation as selection strengthens. The simulation compares corrections under departures from the assumed strength, shape, functional form, and cross-population stability of selection. Across 24 simulation configurations, the correction has the lowest average and maximum RMSE among feasible methods (Section~\ref{sec:sim}). In the application, for US states, corrected mean frailty gaps widen by 20\% at ages 65--69 and 29\% at ages 70--74, while rankings remain largely unchanged (Section~\ref{sec:app}).

The remainder of the paper is organised as follows. Section~\ref{sec:setup} sets out the problem of death attrition in health comparisons, and Section~\ref{sec:existing} reviews existing approaches. Section~\ref{sec:method} presents the proposed correction and its identification properties, and Section~\ref{sec:estimation} develops estimation and inference. Section~\ref{sec:sim} compares the correction with the alternatives in simulations, and Section~\ref{sec:app} applies it to older adults across US states. Section~\ref{sec:discussion} discusses limitations and extensions. Proofs and details of data construction are given in the appendices.

%=====================================================================
\section{Mortality selection in health comparisons}\label{sec:setup}
%=====================================================================

\subsection{Populations, survival and health}

A population, indexed by $c$, is a group followed from a common origin. In the application, $c=(s,x,g)$ consists of individuals of sex $x$ resident in state $s$ who are aged $g$ in the survey year, that is, one birth cohort of one sex in one state. Time $t\ge0$ is measured from an origin age of 20 years, and $T$ denotes remaining lifetime from that age. The survey takes place $t_c$ years after the origin ($t_c=g-20$), so a member is observed only if $T>t_c$. Write $R=1(T>t_c)$ and $p_c=\Prob(T>t_c\mid c)$ for the surviving share of the population; life tables provide $p_c$.

Each member has a health rank $\eps\in[0,1]$, uniformly distributed within the population, with higher ranks denoting worse health. Health at the survey age is $Y=h_c(\eps)$, where $h_c$ is nondecreasing and left-continuous and may differ arbitrarily across populations; $h_c$ is therefore the quantile function of the population health distribution. The target is the distribution $F_c$ of $Y$ over all members of the population, with quantile function $Q_c(u)=\inf\{y:F_c(y)\ge u\}=h_c(u)$, and comparisons of its means and quantiles across populations. For members who died before the survey, $Y$ is the health they would have had at the survey age, so that $F_c$ is a latent, `immortal-cohort' distribution in the sense of \citet{kurland2009}. This estimand answers the question of how populations' health would compare had mortality not selected them differently, which is the question implicitly posed when survey-based comparisons are used to compare population health. It is not the effect of any intervention. \citet{kurland2009} caution that unconditional models of this kind implicitly extrapolate outcomes beyond death and are inappropriate when the aim is to describe individual trajectories or the experience of survivors; the estimand here is explicitly the latent distribution of the full cohort, and I state it as such rather than as a description of any observable population. Because life tables chain the period mortality of state residents, $c$ is a synthetic resident cohort rather than a closed cohort; I return to migration in Section~\ref{sec:app}.

\subsection{The selection problem}\label{sec:selection}

Let $\pi_c(e)=\Prob(R=1\mid c,\eps=e)$ denote the survival probability at rank $e$, and let
\[
\tau_c(e)=\Prob(\eps\le e\mid c,R=1)=p_c^{-1}\int_0^e\pi_c(u)\,\dd u
\]
be the distribution of ranks among survivors, with quantile function $\tau_c^{-1}$. Write $F_c^R$ for the distribution of $Y$ among survivors, which the survey identifies, and $Q_c^R(u)=\inf\{y:F_c^R(y)\ge u\}$, with $Q_c^R(1)=\lim_{u\uparrow1}Q_c^R(u)$. If $\pi_c>0$ almost everywhere, then
\begin{equation}\label{eq:quantile}
F_c(y)=\tau_c^{-1}\{F_c^R(y)\},\qquad \E(Y\mid c)=p_c\,\E\{Y/\pi_c(\eps)\mid c,R=1\}.
\end{equation}
The first identity evaluates survivor quantiles at shifted ranks; the second is inverse probability weighting \citep{horvitz1952,robins1995,wooldridge2007}. Both require the survival profile $\pi_c$. Life tables identify only its average $p_c$, and the survey identifies only the survivor distribution. Every approach to mortality selection supplies $\pi_c$ in some way, explicitly or implicitly.

%=====================================================================
\section{Existing approaches}\label{sec:existing}
%=====================================================================

Table~\ref{tab:approaches} summarises seven approaches in terms of the survival profile they assume.

\begin{table}[t]
\centering\small
\caption{Approaches to mortality selection in health comparisons}\label{tab:approaches}
\begin{tabular}{>{\raggedright\arraybackslash}p{3.5cm}>{\raggedright\arraybackslash}p{5.3cm}>{\raggedright\arraybackslash}p{3.3cm}>{\raggedright\arraybackslash}p{2.3cm}}
\toprule
Approach & Implied assumption about who died & Data needed & Output \\
\midrule
\midrule
Survey as is & Death unrelated to health; populations' age--sex mix as among survivors & Survey & Point \\ \midrule
Reweighting & Death unrelated to health, $\pi_c\equiv p_c$ & Survey, life tables & Point \\ \midrule
Imputing the dead & Dead have a fixed health value: the worst, or the frailest survivors' \citep{petrie2011} & Survey, life tables & Point \\ \midrule
IPW or joint models with linkage & Survival modelled from characteristics measured before death \citep{baeten2013,heiss2011} & Survey linked to deaths & Point \\ \midrule
Decomposition & Mortality separated from morbidity; no imputation of non-survivors' health \citep{allanson2021} & Panel with deaths & Components \\ \midrule
Bounds & Only that worse health does not raise survival \citep{manski1989,lee2009,boussim2026} & Survey, life tables & Interval \\ \midrule
Proposed & Survival tied to health rank through a common relative risk & Survey, life tables, published hazard ratio & Point \\
\bottomrule
\end{tabular}
\end{table}

\textit{Survey as is and reweighting.} Most comparisons use survey weights as reported, which describe survivors. Reweighting each cohort--sex group to its size at the origin, by $1/p_c$, restores the composition of the population but assumes $\pi_c\equiv p_c$, that is, that survivors are a random sample of the group.

\textit{Imputing the dead.} \citet{petrie2011} assign death zero on a quality-of-life scale or the lowest observed survivor health. On a frailty index, however, the mathematical ceiling need not represent an attainable health state.

\textit{Linked-data methods.} \citet{baeten2013} estimate survival weights using Dutch survey and registry data, correcting also for institutionalisation. Their correction widens income-related health gaps by up to 13\% for men and 10\% for women, but excludes selection before the first interview. \citet{heiss2011} jointly models health and mortality with a shared latent process. The simulation uses true survival weights as an infeasible oracle.

\textit{Decomposition.} \citet{allanson2021} remove known non-survivors from initial distributions rather than imputing later health, showing that survivor-based imputation attenuates the direct effect of mortality selection.

\textit{Bounds.} If $\pi_c$ is assumed only to be nonincreasing, the data identify a set. Write $\bar y$ and $\underline y$ for the upper and lower endpoints of the support of $Y$.

\begin{proposition}\label{prop:bounds}
Suppose $\pi_c$ is nonincreasing with $\int_0^1\pi_c(u)\,\dd u=p_c\in(0,1)$, and let $h_c$ be nondecreasing. Then $e\le\tau_c(e)\le\min(1,e/p_c)$ for all $e\in[0,1]$; equivalently, $F_c(y)\le F_c^R(y)\le\min\{1,F_c(y)/p_c\}$ for all $y$. Consequently,
\[
Q_c^R(u)\le Q_c(u)\le Q_c^R(u/p_c)\quad\text{for }u<p_c,\qquad
Q_c^R(u)\le Q_c(u)\le\bar y\quad\text{for }u\ge p_c .
\]
The bounds are sharp: the lower bounds are attained by independence, $\pi_c\equiv p_c$, and both upper bounds are attained by the profile $\pi_c(e)=1\{e\le p_c\}$, which concentrates all mortality on the frailest $1-p_c$ of the population, and are approached by strictly positive nonincreasing profiles.
\end{proposition}

\begin{corollary}\label{cor:meanbounds}
Under the conditions of Proposition~\ref{prop:bounds}, if $Y$ is integrable then
\[
\E(Y\mid c,R=1)\;\le\;\E(Y\mid c)\;\le\;p_c\,\E(Y\mid c,R=1)+(1-p_c)\,\bar y ,
\]
and both bounds are sharp. The upper bound coincides with the bound obtained without the monotonicity restriction; monotonicity therefore raises only the lower bound, from $p_c\E(Y\mid c,R=1)+(1-p_c)\underline y$ to $\E(Y\mid c,R=1)$.
\end{corollary}

The bounds allow discrete health measures. The upper quantile bound adapts the trimming argument of \citet{lee2009}; the mean bounds parallel those for school coverage in \citet{boussim2026}.
%=====================================================================
\section{The proposed correction}\label{sec:method}
%=====================================================================

\subsection{Survival as a selection equation}

Each member of a population follows a path of mortality risk over the life course, which may depend on health at every age, on behaviour, on circumstances and on chance. Whatever the path, an individual with cumulative hazard $\Lambda(t_c)$ along the latent path that the individual would have followed survives with probability $\exp\{-\Lambda(t_c)\}$, and the object the correction requires is the rank-conditional average
\[
\pi_c(e)=\E[\exp\{-\Lambda(t_c)\}\mid c,\eps=e].
\]
I restrict this average profile, not the paths that generate it.

\begin{assumption}\label{ass:mph}
In population $c$, a member of health rank $e$ survives to the survey with probability
\begin{equation}\label{eq:attrition}
\pi_c(e)=\exp\{-\varphi(e)H_c\},
\end{equation}
where $H_c>0$ is a population constant and $\varphi$ is a nondecreasing function on $[0,1]$, positive almost everywhere, with $\int_0^1\varphi(u)\,\dd u=1$, common to all populations.
\end{assumption}

Equivalently, a member survives if $\varphi(\eps)H_c\le V$, where $V$ is standard exponential and independent of $\eps$ within the population. In logarithms, survival is the event $\log \varphi(\eps)+\log H_c\le\log V$: a selection equation with an index in the health rank, a population effect, and an extreme-value error, which is the complementary log--log model for grouped survival data \citep{prentice1978}. I refer to $\varphi(e)$ as the relative risk at rank $e$ and to $H_c$ as the population's accumulated risk. The normalisation $\int_0^1 \varphi=1$ separates the scale of $\varphi$ from $H_c$. Any positive nonincreasing profile with $\int_0^1\{-\log\pi_c(u)\}\,\dd u<\infty$ can be written in the form \eqref{eq:attrition} for a population-specific $\varphi_c$, and monotonicity of $\varphi_c$ is equivalent to monotonicity of $\pi_c$. The substantive content of Assumption~\ref{ass:mph} is therefore that $\varphi_c=\varphi$ is common, so that populations differ only in the level $H_c$. Given $\varphi$, that level is determined by the life tables, since
\begin{equation}\label{eq:level}
p_c=\int_0^1\exp\{-\varphi(e)H_c\}\,\dd e .
\end{equation}

\begin{theorem}\label{thm:correction}
Let Assumption~\ref{ass:mph} hold and let $0<p_c<1$. Then the right-hand side of \eqref{eq:level} is continuous and strictly decreasing in $H_c$, with limits $1$ and $0$, so that $H_c$ is uniquely determined by $p_c$; $\pi_c$ follows from \eqref{eq:attrition}; and $F_c$ follows from \eqref{eq:quantile}. Hence $(p_c,F_c^R,\varphi)$ identify $F_c$.
\end{theorem}
Selection is stronger where survival is lower, as the following comparative statics result establishes.
\begin{proposition}\label{prop:gradient}
Let Assumption~\ref{ass:mph} hold with $\varphi$ not almost everywhere constant. Then $\tau_c(e)$ is strictly decreasing in $p_c$ for each $e\in(0,1)$. Consequently, for a fixed survivor distribution $F_c^R$, the corrected quantile function $Q_c(u)=Q_c^R\{\tau_c(u)\}$ is nondecreasing as $p_c$ falls, and strictly increasing wherever $Q_c^R$ is strictly increasing.
\end{proposition}

The correction therefore separates populations along the mortality gradient, holding survivor distributions fixed.

\subsection{Motivation}\label{sec:motivation}

Assumption~\ref{ass:mph} is a threshold-crossing description of selection of the kind used throughout economics \citep{heckman1979}. In the health-capital model of \citet{grossman1972}, death occurs when the stock of health falls below a minimum; $V$ may be interpreted as the cumulative depreciation an individual can absorb before reaching that minimum, and $\varphi(\eps)H_c$ as the depreciation implied by the individual's rank and population. Four features make the specification suitable for population comparisons.

\textit{Life-course variation.} Only rank-conditional cumulative survival is restricted; age-specific hazards need not be proportional. Unrelated mortality risks are averaged into $\pi_c$. A proportional-hazards frailty model implies the specification \citep{vaupel1979}, but is stronger. Jensen's inequality gives $\varphi(e)H_c\le\E\{\Lambda(t_c)\mid c,\eps=e\}$: the index is a certainty-equivalent cumulative risk.

\textit{Common multiplicative risk.} State-level determinants of mortality enter through $H_c$, identified from life tables by \eqref{eq:level}, consistent with multiplicative survival models \citep{cox1972}.

\textit{Ranks rather than levels.} Equal ranks imply equal relative cumulative risks across populations. The selection model and weights are invariant to strictly increasing transformations, even population-specific ones; the estimand and calibration are not.

\textit{External calibration.} The common function $\varphi$ is calibrated from mortality follow-up studies.

The assumption is not testable with surveys and life tables alone. Linked data permit tests using complementary log--log regressions with population interactions, although follow-up survival need not represent lifetime selection. Section~\ref{sec:sim} examines heterogeneous rank gradients.

\subsection{Calibrating the relative risk}\label{sec:calibration}

I take the relative risk to be exponential in the health rank,
\begin{equation}\label{eq:exprank}
\varphi_\beta(e)=\frac{\exp(\beta e)}{\int_0^1\exp(\beta u)\,\dd u}=\frac{\beta\exp(\beta e)}{\exp(\beta)-1}\qquad(0\le e\le1,\ \beta\ge0),
\end{equation}
with $\varphi_0\equiv1$. The frailest member of a population is then $e^{\beta}$ times the cumulative risk of the healthiest, and the squared coefficient of variation of $\varphi_\beta(\eps)$ is $\beta(e^{2\beta}-1)/\{2(e^{\beta}-1)^2\}-1$. The exponential form is the rank analogue of the log-linear hazard in the Cox model, it is bounded for given $\beta$, so that correction weights are bounded (Remark~\ref{rem:weights}), and it has a single parameter that published evidence can determine.

Cohort studies report the association between a health measure and mortality as a hazard ratio $\lambda$ per increment $\delta$ of the measure. For the frailty index, the meta-analysis of \citet{kojima2018} includes 18 cohorts from 19 studies, of which 13 report hazard ratios per 0.01 increase; pooling those 13 gives $\lambda=1.039$ per $\delta=0.01$, with 95\% confidence interval 1.033 to 1.044. A United States estimate based on the Health and Retirement Study, adjusted for age and sex, is 1.04 per 0.01 \citep{theou2023}, which is close to the pooled value and drawn from a population closer to the one analysed here. I convert $\lambda$ to the rank scale by equating the relative risk between the 10th and 90th percentiles of the measure, $q_{0.1}$ and $q_{0.9}$, in the population studied:
\begin{equation}\label{eq:beta}
\beta=\frac{\log\lambda}{\delta}\cdot\frac{q_{0.9}-q_{0.1}}{0.8}.
\end{equation}
The factor $1/\delta$ expresses the published hazard ratio per unit of the measure; with $\delta=0.01$ it equals 100.

A hazard ratio estimated over a few years of follow-up describes relative risk over that horizon, whereas $\varphi$ describes cumulative survival over several decades. If the association between current health and mortality weakens over long horizons, $\varphi$ is flatter than the published hazard ratio implies and the calibrated correction is too large. The published evidence points in this direction: the meta-regression in \citet{kojima2018} finds that cohorts with shorter follow-up report larger hazard ratios per unit of the index. Section~\ref{sec:app} therefore reports how the results vary with $\lambda$; by Proposition~\ref{prop:beta} the corrected distribution is monotone in $\beta$, so this sensitivity analysis is monotone by construction.

\begin{proposition}\label{prop:beta}
Fix $p\in(0,1)$ and a survivor distribution $F^R$, and let $\tau_\beta$ denote the survivor rank distribution generated by \eqref{eq:exprank}--\eqref{eq:level}. Then:
\begin{enumerate}[label=(\roman*)]
\item $\beta\mapsto\tau_\beta(e)$ is nondecreasing for every $e\in[0,1]$, so that the corrected quantile function, and hence the corrected mean and every corrected quantile, are nondecreasing in $\beta$;
\item at $\beta=0$, $\tau_0(e)=e$, $\pi\equiv p$, and the correction is reweighting by $1/p$;
\item as $\beta\to\infty$, $\tau_\beta(e)\to\min(e/p,1)$ for every $e$. If $Y$ is bounded, the corrected mean converges to $p\,\E(Y\mid R=1)+(1-p)\,Q^R(1)$: all deaths are assigned the largest health value observed among survivors.
\end{enumerate}
\end{proposition}

Part (iii) states the correct steep-gradient limit. It is strictly below the sharp upper bound of Corollary~\ref{cor:meanbounds} unless the frailest survivors attain the top of the support, so the specification does not nest the imputation of the worst possible value. It does approach the conservative variant reported by \citet{petrie2011}.

%=====================================================================
\section{Estimation and inference}\label{sec:estimation}
%=====================================================================

The correction combines three sources that are never linked: life tables, which provide survival; a published hazard ratio, which provides the relative risk; and a survey of survivors. I describe the estimator of each input, the corrected distributions, the bounds, and inference.

\subsection{Survival to the survey}

For population $c=(s,x,g)$, born in year $b=y_0-g$ where $y_0$ is the survey year, survival from the origin age 20 to the survey is the product of the one-year survival probabilities experienced by the cohort,
\[
\hat p_c=\prod_{k=20}^{g-1}\{1-q_{s,x}(k,\,b+k)\},
\]
where $q_{s,x}(k,y)$ is the period life-table probability that a resident of state $s$ and sex $x$ aged $k$ in year $y$ dies before reaching age $k+1$. Life tables are computed from complete death registration.

\subsection{The relative risk}

The rank coefficient is $\hat\beta=\{\log\hat\lambda/\delta\}(\hat q_{0.9}-\hat q_{0.1})/0.8$ by \eqref{eq:beta}, where $\hat q_{0.1}$ and $\hat q_{0.9}$ are the survey-weighted 10th and 90th percentiles of the health measure among all respondents analysed. Its uncertainty is obtained from the published confidence interval: on the log scale, the standard error of $\log\hat\lambda$ is the width of the interval divided by $2\times1.96$, which equals 0.0027 for the frailty index. In each population, $\hat H_c$ solves $\int_0^1\exp\{-\varphi_{\hat\beta}(e)H\}\,\dd e=\hat p_c$, and the survivor rank distribution is $\hat\tau_c(e)=\hat p_c^{-1}\int_0^e\exp\{-\varphi_{\hat\beta}(u)\hat H_c\}\,\dd u$; both are evaluated on a grid of 4000 ranks and inverted by linear interpolation.

\subsection{Survivor ranks}

Let respondent $i$ in population $c=(s,x,g)$ have health $Y_i$ and survey weight $w_i$. Because each state--sex--age cell contains about 85 respondents on average, I estimate the survivor distribution in $c$ by pooling neighbouring ages of the same state and sex with Gaussian kernel weights. Writing $v_{ci}=K_h(g_i-g)\,w_i$ for respondents of state $s$ and sex $x$ in the age group analysed, with $K_h$ the Gaussian kernel of bandwidth $h=2$ years,
\[
\hat F^R_c(y)=\frac{\sum_i v_{ci}\,1(Y_i\le y)}{\sum_i v_{ci}} .
\]
Pooling reduces variance at the cost of a bias of order $h^2$, since adjacent cohorts differ mainly in the level of health. Each respondent's survivor-rank interval is $(a_i,b_i]$ with $a_i=\hat F^R_c(Y_i-)$ and $b_i=\hat F^R_c(Y_i)$; tied values share an interval.

\subsection{Corrected distributions}

The plug-in estimator of the corrected distribution is $\hat F_c=\hat\tau_c^{-1}\circ\hat F^R_c$, by \eqref{eq:quantile}. It allocates to respondent $i$ the weight
\begin{equation}\label{eq:weights}
\omega_i=\frac{v_{ci}}{\hat p_c}\,\frac{\hat\tau_c^{-1}(b_i)-\hat\tau_c^{-1}(a_i)}{b_i-a_i},
\end{equation}
so that tied respondents share the population mass of their survivor-rank interval in proportion to their survey weights. The weights \eqref{eq:weights} reproduce $\hat F_c$ exactly after normalisation, and $\sum_{i\in c}\omega_i=(\sum_{i\in c}v_{ci})/\hat p_c$ is the estimated size of the population at the origin; the factor $1/\hat p_c$ performs this restoration. If the weights are normalised so that $\sum_{i\in c}v_{ci}=\hat p_c$, corresponding to a unit cohort at the origin, then $\sum_{i\in c}\omega_i=1$.

\begin{remark}\label{rem:weights}
Without ties, $b_i-a_i=v_{ci}/\sum_j v_{cj}$, and $\omega_i$ equals the inverse probability weight $v_{ci}/\hat\pi_c(\hat\eps_i)$, with $\hat\eps_i=\hat\tau_c^{-1}(b_i)$, up to an error of the order of the respondent's weight share; with ties, \eqref{eq:weights} is the exact allocation of the block's population mass and does not reduce to a point evaluation of $\hat\pi_c$. Because $\hat\tau_c^{-1}$ is convex with slope bounded by $\hat p_c/\hat\pi_c(1)$, the weights satisfy $\omega_i/v_{ci}\le\exp\{\varphi_{\hat\beta}(1)\hat H_c\}$, which bounds the correction weight relative to the survey weight.
\end{remark}

For a state or any group of populations, the corrected distribution is the $\omega$-weighted empirical distribution of its respondents, and its mean, median or other quantiles are the corresponding weighted statistics. The reweighted survey uses weights $v_{ci}/\hat p_c$ and the survey as is uses $w_i$. Gaps between groups of states are differences of these statistics, averaged with equal weights over the states in each group. Standardised versions rescale the weights so that every state has the same age--sex composition at the origin, which separates selection within populations from differences in composition.

\subsection{Bounds}

The bounds of Proposition~\ref{prop:bounds} and Corollary~\ref{cor:meanbounds} are computed population by population: the lower bound is the reweighted survey, and the upper bound adds to each population a mass $(1-\hat p_c)$ times its size at the origin at the top of the index scale, representing the dead as frailer than every survivor. For a gap between groups of states, the bounds combine the lower bounds of one group with the upper bounds of the other. Following Proposition~\ref{prop:beta}, I also report the upper bound obtained with $\bar y^{*}=0.7$ as a sensitivity analysis under an additional support restriction.

\subsection{Inference}

The survey and the published hazard ratio are independent sources of uncertainty, and I propagate both with a joint bootstrap. For $r=1,\ldots,R$:
\begin{enumerate}[label=(\alph*)]
\item draw $\log\lambda^*_r$ from a normal distribution with mean $\log\hat\lambda$ and the published standard error;
\item within each survey stratum with $n_h\ge2$ primary sampling units, draw $n_h-1$ units with replacement and multiply the weights of respondents in a unit drawn $m$ times by $m\,n_h/(n_h-1)$, the rescaling bootstrap of \citet{raowu1988} and \citet{raowuyue1992}; strata with a single unit are retained unchanged;
\item recompute $\hat F^R_c$, the ranks, $\hat\beta$, $\hat H_c$, $\hat\tau_c$, the weights $\omega_i$ and every reported statistic using $\lambda^*_r$ and the replicate weights.
\end{enumerate}
Percentile intervals are obtained from $R=1000$ replicates, and comparisons of two states use the bootstrap standard deviation of their difference. The rescaling bootstrap is used in practice for non-smooth statistics because the jackknife performs poorly for them; formal results for survey quantiles are narrower than for means. Consistency of bootstrap quantile estimators and of their variance estimators under with-replacement resampling of primary units is established by \citet{shaochen1998}, and \citet{contimarella2015} propose a modified rescaled bootstrap for finite-population quantiles in which the correction is applied to the quantiles rather than to the weights. I use the standard rescaling scheme for both means and medians and treat the median intervals as approximations, noting that with a coarse index the median is a non-regular functional in any case.

The bootstrap does not capture sampling error in the life tables, the variance contribution of single-unit strata, or the transfer of a published hazard ratio to another population and horizon; the last is assessed by the simulations of Section~\ref{sec:sim} and the sensitivity analysis of Section~\ref{sec:app}. Pairwise comparisons across states are reported without adjustment for multiplicity.

\subsection{Properties}

\begin{proposition}\label{prop:consistency}
Let Assumption~\ref{ass:mph} hold with $z=\varphi_\beta$ given by \eqref{eq:exprank}, let $\beta$ lie in a compact set $K\subset[0,\infty)$ with $\hat\beta\in K$ and $\hat\beta\to\beta$ in probability, let $p_c\in(0,1)$ be known, and suppose $\sup_y|\hat F^R_c(y)-F^R_c(y)|\to0$ in probability as the number of respondents in $c$ grows. Then $\sup_y|\hat F_c(y)-F_c(y)|\to0$ in probability. If $Y$ is bounded, the corrected mean is consistent, and the corrected quantile at level $u$ is consistent whenever $u$ is a continuity point of $Q_c$.
\end{proposition}

The proof in Appendix~\ref{app:proofs} uses joint continuity of $\tau_c^{-1}$ in the rank and in $\beta$. Three qualifications apply. First, uniform convergence of $\hat F^R_c$ holds for design-consistent survey estimators within cells; age pooling with a fixed bandwidth leaves a bias of order $h^2$, so the statement applies to the cell estimator, or to pooling with $h\to0$. Second, if $p_c$ is estimated, the additional condition $\hat p_c\to p_c$ is required, and the argument is unchanged since $H(\beta,p)$ is jointly continuous. Third, consistency of $\hat\beta$ requires the published hazard ratio to describe the populations compared; the relative risk is the input whose error dominates in practice, and Section~\ref{sec:sim} quantifies the consequences when it is misspecified. For a discrete health measure, the quantile condition fails only at the countably many levels corresponding to jumps of $Q_c$, and the estimated median carries a finite-sample discretisation bias that vanishes as the sample grows.

%=====================================================================
\section{Simulation comparison}\label{sec:sim}
%=====================================================================

The simulation evaluates robustness to misspecified selection strength, shape, functional form, cross-population gradients and mortality levels.

\subsection{Design}

The design reproduces the structure of the application with a known truth. There are 51 populations, called states and indexed by $s$, each with 10 cohort--sex groups indexed by $j$, so that a group $(s,j)$ plays the role of a population $c$ in Section~\ref{sec:setup}. Each state has a mortality level $\ell_s\sim N(0,1)$ and a health location $\theta_s=0.6\,\ell_s+0.8\,\nu_s$ with $\nu_s\sim N(0,1)$ independent, so that higher-mortality states are frailer on average, but imperfectly so. The states are drawn once and held fixed across replications.

\textit{Survival.} Group $j$ of state $s$ has survival to the survey $p_{sj}=b_j^{\exp(0.3\ell_s)}$, where $b_1,\ldots,b_{10}$ are equally spaced, so that higher mortality lowers survival in every group. In the base design $b_j$ runs from 0.62 to 0.84 and survival ranges from 0.44 to 0.91, which covers the application. A high-mortality design uses $b_j$ from 0.40 to 0.70 (survival 0.21 to 0.83) and a low-mortality design uses $b_j$ from 0.80 to 0.93 (survival 0.68 to 0.96).

\textit{Health.} A member of state $s$ with health rank $e$ has health
\[
h_s(e)=\min\bigl[1,\;\mathrm{round}\{22\,B^{-1}(e)\exp(0.15\,\theta_s)\}/22\bigr],
\]
where $B^{-1}$ is the quantile function of the beta distribution with parameters 1.6 and 7. Health takes 23 values, ties are frequent as for the frailty index, the mean is about 0.19, and $h_s$ is common to all groups of a state. The right-skewed shape is consistent with the distributional regularities documented for frailty indices \citep{searle2008,theou2023}.

\textit{Selection.} Each group has the same size at the origin. A member of rank $e$ survives with probability $\pi_{sj}(e)$, determined by the scenario and scaled so that its average over ranks equals $p_{sj}$. The published rank coefficient is $\beta_0=1.63$, close to the value calibrated in the application.

\textit{Survey.} In each replication and group, $n$ survivors are drawn independently from the survivor rank distribution, with density proportional to $\pi_{sj}$, and their health is recorded. The number of respondents is held fixed, so that the design contains no binomial variation in group size. Each respondent receives survey weight $p_{sj}/n$, so that a group's total weight equals its surviving share of a unit cohort.

\textit{Targets.} The target for state $s$ is its mean or median health over all members at the origin, survivors and dead. The estimands are the gaps in mean and in median health between the ten states with the lowest survival, those with the highest $\ell_s$, and the ten with the highest survival, averaged with equal weights over states; their true values are 0.030 and 0.032.

\subsection{Approaches compared}

Each approach estimates every state's mean and median, and its gap estimate is the difference between the two groups of ten states.
\begin{enumerate}[label=(\alph*)]
\item \textit{Survey as is}: weights $p_{sj}/n$.
\item \textit{Reweighting}: weights $1/n$, which restore equal group sizes at the origin.
\item \textit{Imputing the worst value}: each group's dead, a mass $1-p_{sj}$, are assigned health 1.
\item \textit{Imputing the frailest survivors, $1-p$ share}: each group's dead are assigned the health of the $\mathrm{round}\{(1-p_{sj})n\}$ respondents with the highest health values, with total weight $1-p_{sj}$.
\item \textit{Imputing the frailest survivors, $(1-p)/p$ share}: as (d), using the $\min[n,\mathrm{round}\{(1-p_{sj})n/p_{sj}\}]$ frailest respondents, so that the dead are matched to the frailest survivors in proportion to their number relative to survivors.
\item \textit{Proposed}: survivor ranks are computed within each group, ties are treated as in Section~\ref{sec:estimation}, and the correction uses the exponential relative risk with $\hat\beta=\beta_0\exp(\delta)$, where $\delta\sim N(0,0.1^2)$, drawn afresh in each replication, represents the sampling error of the published hazard ratio; the published relative standard error is about 7\%, so this choice is conservative.
\item \textit{Oracle}: inverse probability weighting with each respondent's true survival probability, weights $(p_{sj}/n)/\pi_{sj}(\eps_i)$. This estimator is infeasible without linked mortality data and serves as a benchmark.
\end{enumerate}
Approaches (a) to (f) use only what the analyst observes. I also compute the bounds of Proposition~\ref{prop:bounds} on the gap in means.

\subsection{Scenarios and performance measures}

All scenarios use the same published input $\beta_0$; the true survival profile varies, reflecting the analyst's information set.
\begin{enumerate}[label=(\Alph*)]
\item \textit{Model correct}: $\pi_{sj}(e)=\exp\{-\varphi(e)H_{sj}\}$ with $\varphi$ exponential, \eqref{eq:exprank}, and $\beta=\beta_0$.
\item[(B--E)] \textit{Relative risk misstated}: as A with true $\beta$ equal to $0.75\beta_0$, $0.5\beta_0$, $1.25\beta_0$ and $1.5\beta_0$, so that selection is 25\% or 50\% weaker or stronger than the published hazard ratio implies. A deviation of 25\% is about twice the half-width of the published confidence interval on the rank scale.
\item[(F)] \textit{Gamma relative risk}: $\varphi$ is the quantile function of a gamma distribution with the same squared coefficient of variation, 0.21, as the exponential with $\beta_0$. Gamma frailty is the canonical specification in the heterogeneity literature \citep{vaupel1979}.
\item[(G)] \textit{Probit selection}: $\pi_{sj}(e)=\Phi(\alpha_{sj}-\gamma e)$, the selection equation with a normal error \citep{heckman1979} rather than an extreme-value error, with $\gamma=1.09$ chosen so that the ratio of cumulative risks between ranks 0.9 and 0.1 at survival 0.75 matches $\beta_0$ by the rule \eqref{eq:beta}.
\item[(H)] \textit{Gradient not common}: $\varphi_s$ is exponential with $\beta_s=\beta_0\exp(0.3\,\ell_s)$, so that excess mortality in high-mortality states is concentrated among their frailest members.
\end{enumerate}
Each scenario is run in the three mortality designs with $n=70$ respondents per group and 200 replications; scenarios A and H are also run in the base design with $n=35$ and 140.

For each approach and configuration I compute the bias and root mean squared error of the gap estimates across replications, and the average Spearman correlation between estimated and true state means. To compare approaches across the 24 configurations, I report each approach's average and largest root mean squared error, the number of configurations in which it has the smallest root mean squared error among the feasible approaches (a) to (f), and its largest regret, defined as the excess of its root mean squared error over that of the best feasible approach in the same configuration. Regret measures the loss from committing to an approach before knowing which configuration holds.

\subsection{Results}

\begin{table}[t]
\centering\footnotesize
\caption{Performance of each approach across the 24 configurations of scenario and mortality design}\label{tab:simsum}
\setlength{\tabcolsep}{3.2pt}
\begin{tabular}{lrrrrrrrrr}
\toprule
 & \multicolumn{4}{c}{Gap in means} & \multicolumn{4}{c}{Gap in medians} & Rank \\
Approach & Avg & Max & Regret & Best & Avg & Max & Regret & Best & corr. \\
\midrule
Survey as is & 16.2 & 44.3 & 20.7 & 2 & 20.6 & 45.2 & 20.3 & 0 & 0.91 \\
Reweighting & 17.2 & 47.3 & 23.0 & 0 & 21.5 & 47.4 & 23.4 & 0 & 0.90 \\
Impute worst value & 117.1 & 173.8 & 166.4 & 0 & 274.8 & 781.4 & 763.5 & 1 & 0.71 \\
Impute frailest, $1-p$ share & 14.5 & 52.9 & 24.6 & 4 & 18.5 & 56.0 & 30.8 & 2 & 0.91 \\
Impute frailest, $(1-p)/p$ share & 23.5 & 67.0 & 41.4 & 2 & 30.1 & 75.5 & 50.4 & 3 & 0.82 \\
Proposed & 7.7 & 28.2 & 5.9 & 16 & 10.4 & 33.4 & 7.5 & 18 & 0.96 \\
Oracle (linked data) & 2.5 & 3.9 & -- & -- & 8.2 & 8.9 & -- & -- & 0.96 \\
\bottomrule
\end{tabular}

\smallskip
\parbox{0.97\textwidth}{\footnotesize Avg and Max: average and largest root mean squared error of the gap over the 24 configurations; Regret: largest excess of root mean squared error over the best feasible approach in the same configuration; Best: number of configurations in which the approach has the smallest root mean squared error among feasible approaches; Rank corr.: average Spearman correlation between estimated and true state means. Errors are multiplied by 1000; the true gaps are 30 for means and 32 for medians.}
\end{table}

\begin{table}[p]
\centering\scriptsize\renewcommand{\arraystretch}{0.85}
\caption{Bias of the estimated gap in mean health between the ten lowest-survival and ten highest-survival states, by scenario and mortality design}\label{tab:simbias}
\setlength{\tabcolsep}{3pt}
\begin{tabular}{llrrrrrrr}
\toprule
 & Mortality & Survey & Re- & Impute & Frailest & Frailest & & \\
Scenario & design & as is & weighting & worst & $1-p$ & $(1-p)/p$ & Proposed & Oracle \\
\midrule
A. Model correct & High mortality & $-24.5$ & $-26.8$ & $170.3$ & $-26.9$ & $-45.2$ & $\mathbf{-0.8}$ & $0.1$ \\
 & Base & $-13.9$ & $-14.7$ & $118.6$ & $-2.1$ & $-17.3$ & $\mathbf{0.1}$ & $0.3$ \\
 & Low mortality & $-7.1$ & $-7.3$ & $64.3$ & $8.4$ & $5.2$ & $\mathbf{-0.3}$ & $-0.3$ \\
B. Relative risk 25\% weaker & High mortality & $-19.0$ & $-20.9$ & $171.6$ & $-19.4$ & $-39.8$ & $\mathbf{8.3}$ & $0.2$ \\
 & Base & $-10.9$ & $-11.5$ & $120.1$ & $\mathbf{2.1}$ & $-13.8$ & $3.9$ & $-0.1$ \\
 & Low mortality & $-5.2$ & $-5.3$ & $65.8$ & $10.8$ & $7.5$ & $\mathbf{1.8}$ & $0.0$ \\
C. Relative risk 50\% weaker & High mortality & $-13.3$ & $-14.6$ & $173.0$ & $\mathbf{-11.5}$ & $-33.8$ & $17.2$ & $-0.1$ \\
 & Base & $\mathbf{-7.2}$ & $-7.6$ & $122.1$ & $7.2$ & $-9.4$ & $8.4$ & $0.1$ \\
 & Low mortality & $\mathbf{-3.4}$ & $-3.5$ & $67.2$ & $12.9$ & $9.6$ & $3.7$ & $0.1$ \\
D. Relative risk 25\% stronger & High mortality & $-29.5$ & $-32.1$ & $169.0$ & $-33.7$ & $-50.1$ & $\mathbf{-9.1}$ & $-0.3$ \\
 & Base & $-17.4$ & $-18.4$ & $116.7$ & $-6.9$ & $-21.3$ & $\mathbf{-4.4}$ & $-0.1$ \\
 & Low mortality & $-8.7$ & $-9.0$ & $63.1$ & $6.3$ & $3.1$ & $\mathbf{-2.1}$ & $-0.3$ \\
E. Relative risk 50\% stronger & High mortality & $-33.1$ & $-35.9$ & $168.4$ & $-38.6$ & $-53.3$ & $\mathbf{-16.0}$ & $-0.6$ \\
 & Base & $-20.4$ & $-21.5$ & $115.1$ & $-11.3$ & $-24.9$ & $\mathbf{-8.5}$ & $-0.2$ \\
 & Low mortality & $-10.1$ & $-10.4$ & $62.1$ & $4.5$ & $\mathbf{1.4}$ & $-3.7$ & $-0.1$ \\
F. Gamma relative risk & High mortality & $-24.2$ & $-26.5$ & $170.4$ & $-25.7$ & $-44.9$ & $\mathbf{-0.3}$ & $0.1$ \\
 & Base & $-14.1$ & $-14.9$ & $118.4$ & $-2.0$ & $-17.3$ & $\mathbf{-0.3}$ & $-0.2$ \\
 & Low mortality & $-6.9$ & $-7.1$ & $64.5$ & $8.5$ & $5.3$ & $\mathbf{-0.2}$ & $-0.1$ \\
G. Probit selection & High mortality & $-15.3$ & $-16.5$ & $173.8$ & $-14.0$ & $-35.1$ & $\mathbf{13.9}$ & $0.2$ \\
 & Base & $-10.7$ & $-11.2$ & $120.7$ & $\mathbf{2.6}$ & $-13.4$ & $4.3$ & $-0.0$ \\
 & Low mortality & $-6.4$ & $-6.6$ & $65.0$ & $9.3$ & $6.0$ & $\mathbf{0.4}$ & $-0.1$ \\
H. Gradient not common & High mortality & $-44.2$ & $-47.3$ & $160.2$ & $-52.8$ & $-66.9$ & $\mathbf{-28.1}$ & $-0.2$ \\
 & Base & $-26.2$ & $-27.4$ & $110.2$ & $-17.9$ & $-31.6$ & $\mathbf{-14.4}$ & $-0.1$ \\
 & Low mortality & $-12.7$ & $-13.0$ & $59.6$ & $1.8$ & $\mathbf{-1.4}$ & $-6.4$ & $-0.0$ \\
\bottomrule
\end{tabular}

\smallskip
\parbox{0.97\textwidth}{\footnotesize Values are multiplied by 1000; the true gap is 30. $n=70$ respondents per group and 200 replications; Monte Carlo standard errors are at most 0.6. The smallest absolute bias among the feasible approaches is in bold. Survival ranges: high mortality 0.21--0.83, base 0.44--0.91, low mortality 0.68--0.96.}

\vspace{0.8em}
\caption{Root mean squared error of the estimated gap in mean health between the ten lowest-survival and ten highest-survival states, by scenario and mortality design}\label{tab:simrmse}
\begin{tabular}{llrrrrrrr}
\toprule
 & Mortality & Survey & Re- & Impute & Frailest & Frailest & & \\
Scenario & design & as is & weighting & worst & $1-p$ & $(1-p)/p$ & Proposed & Oracle \\
\midrule
A. Model correct & High mortality & $24.6$ & $26.8$ & $170.3$ & $27.0$ & $45.3$ & $\mathbf{3.8}$ & $2.7$ \\
 & Base & $14.1$ & $14.9$ & $118.6$ & $3.1$ & $17.5$ & $\mathbf{2.8}$ & $2.3$ \\
 & Low mortality & $7.4$ & $7.6$ & $64.3$ & $8.8$ & $5.7$ & $\mathbf{2.3}$ & $2.3$ \\
B. Relative risk 25\% weaker & High mortality & $19.1$ & $21.0$ & $171.6$ & $19.6$ & $39.8$ & $\mathbf{9.3}$ & $2.1$ \\
 & Base & $11.1$ & $11.7$ & $120.1$ & $\mathbf{3.3}$ & $14.0$ & $4.8$ & $2.3$ \\
 & Low mortality & $5.5$ & $5.7$ & $65.8$ & $11.0$ & $7.8$ & $\mathbf{2.7}$ & $2.0$ \\
C. Relative risk 50\% weaker & High mortality & $13.4$ & $14.7$ & $173.0$ & $\mathbf{11.8}$ & $33.9$ & $17.7$ & $2.2$ \\
 & Base & $\mathbf{7.5}$ & $7.9$ & $122.1$ & $7.6$ & $9.7$ & $8.8$ & $2.2$ \\
 & Low mortality & $\mathbf{4.0}$ & $4.1$ & $67.2$ & $13.1$ & $9.8$ & $4.3$ & $2.1$ \\
D. Relative risk 25\% stronger & High mortality & $29.6$ & $32.1$ & $169.0$ & $33.7$ & $50.1$ & $\mathbf{9.8}$ & $3.0$ \\
 & Base & $17.5$ & $18.5$ & $116.7$ & $7.3$ & $21.5$ & $\mathbf{5.2}$ & $2.5$ \\
 & Low mortality & $9.0$ & $9.2$ & $63.1$ & $6.7$ & $3.8$ & $\mathbf{3.1}$ & $2.2$ \\
E. Relative risk 50\% stronger & High mortality & $33.2$ & $35.9$ & $168.4$ & $38.6$ & $53.4$ & $\mathbf{16.3}$ & $3.9$ \\
 & Base & $20.5$ & $21.6$ & $115.1$ & $11.5$ & $25.0$ & $\mathbf{8.8}$ & $2.5$ \\
 & Low mortality & $10.3$ & $10.6$ & $62.1$ & $5.1$ & $\mathbf{2.7}$ & $4.3$ & $2.2$ \\
F. Gamma relative risk & High mortality & $24.3$ & $26.5$ & $170.4$ & $25.8$ & $44.9$ & $\mathbf{3.9}$ & $2.9$ \\
 & Base & $14.3$ & $15.1$ & $118.4$ & $3.2$ & $17.5$ & $\mathbf{2.8}$ & $2.5$ \\
 & Low mortality & $7.2$ & $7.4$ & $64.6$ & $8.8$ & $5.8$ & $\mathbf{2.2}$ & $2.2$ \\
G. Probit selection & High mortality & $15.4$ & $16.6$ & $173.8$ & $\mathbf{14.2}$ & $35.2$ & $14.5$ & $2.4$ \\
 & Base & $10.9$ & $11.3$ & $120.7$ & $\mathbf{3.6}$ & $13.6$ & $5.0$ & $2.3$ \\
 & Low mortality & $6.7$ & $6.9$ & $65.0$ & $9.5$ & $6.3$ & $\mathbf{2.1}$ & $2.0$ \\
H. Gradient not common & High mortality & $44.3$ & $47.3$ & $160.2$ & $52.9$ & $67.0$ & $\mathbf{28.2}$ & $3.9$ \\
 & Base & $26.3$ & $27.4$ & $110.2$ & $18.0$ & $31.7$ & $\mathbf{14.6}$ & $2.5$ \\
 & Low mortality & $12.9$ & $13.2$ & $59.7$ & $2.9$ & $\mathbf{2.6}$ & $6.7$ & $2.1$ \\
\bottomrule
\end{tabular}

\smallskip
\parbox{0.97\textwidth}{\footnotesize Values are multiplied by 1000; designs and replications as in Table~\ref{tab:simbias}. The smallest root mean squared error among the feasible approaches is in bold.}
\end{table}

Table~\ref{tab:simsum} summarises the comparison, and Tables~\ref{tab:simbias} and~\ref{tab:simrmse} report the detail for the gap in means. The proposed correction has the smallest average and the smallest maximum root mean squared error among feasible approaches, for both means and medians. Its average error is about half that of the best alternative, and it is the most accurate feasible approach in 16 of the 24 configurations for means and 18 for medians. The regret comparison is the most informative: its root mean squared error exceeds that of the best feasible approach by at most 5.9 for means and 7.5 for medians, whereas every alternative exceeds the best by at least 20 in some configuration. Its average rank correlation with true state means, 0.96, equals that of the oracle.

\textit{Selection as published} (scenarios A and F). The proposed correction is approximately unbiased in every design, and its root mean squared error is close to that of the oracle, which requires linked data; the shape of the relative risk has little effect. With $n=35$ and 140 respondents per group its root mean squared error is 3.9 and 2.4, against 3.6 and 1.6 for the oracle. The alternatives perform differently across designs. The survey as is and reweighting understate the gap by 24\% of its value with low mortality, 47\% in the base design and 82\% with high mortality. Imputing the worst value overstates it by two to six times its value. The imputations based on the frailest survivors have errors that change sign with mortality: the $1-p$ rule is close to the truth in the base design but understates the gap by as much as the uncorrected survey with high mortality and overstates it with low mortality, while the $(1-p)/p$ rule understates it by more than the survey in the base and high-mortality designs. The latter pattern is consistent with the argument of \citet{allanson2021} that imputation from comparable survivors attenuates the estimated effect of selection.

\textit{Published hazard ratio misstated} (scenarios B to E). The error of the proposed correction is approximately proportional to the misstatement and carries its sign: it overstates the gap when selection is weaker than published and understates it when selection is stronger. A misstatement of 25\%, about twice the published uncertainty, produces a bias of at most about 9, less than a third of the gap, and the correction remains the most accurate approach in five of the six configurations. A misstatement of 50\% produces biases of up to 17. When true selection is half as strong as published, approaches that correct little, namely the uncorrected survey and the $1-p$ imputation, are somewhat more accurate, because there is less selection to correct; when selection is 50\% stronger than published with low mortality, the $(1-p)/p$ imputation is more accurate. Ignoring the hazard ratio does not protect the alternatives: their errors vary with the true strength of selection as much as the error of the proposed correction varies with its misstatement, and with stronger selection the survey understates the gap by up to 33.

\textit{Alternative selection model} (scenario G). The proposed correction remains close to the truth in the base and low-mortality designs, with biases of 4 and 0, although the $1-p$ imputation is slightly more accurate in the base design. With high mortality, where the extreme-value and normal error distributions differ most in the tails, it overstates the gap by 14, approximately the amount by which the best alternative understates it.

\textit{Gradient not common} (scenario H). Excess mortality in high-mortality states falls disproportionately on their frailest members, selection is stronger there than a common relative risk implies, and every feasible approach understates the gap. The proposed correction removes 36\% to 45\% of the survey's error in the high-mortality and base designs and yields the most accurate state rankings among feasible approaches, but it remains far from the oracle, and with low mortality the imputations based on the frailest survivors are more accurate. This failure cannot be detected without linked data, and it biases the correction towards the uncorrected comparison rather than away from it.

For medians, which move in steps of $1/22$ of the index, every approach, including the oracle, carries a finite-sample discretisation bias of about 5, and the proposed correction again has the smallest average and maximum error. The bounds of Proposition~\ref{prop:bounds} contain the true gap in every replication, but their average width ranges from 0.22 to 0.76 across designs, seven to twenty-five times the true gap, and they never determine its sign. The ranking intervals that these bounds support in the sense of \citet{boussim2026} are therefore uninformative in this design.

Two conclusions follow. First, each alternative is accurate only in particular configurations, and which alternative is best depends on mortality and on the true strength of selection, neither of which is known to the analyst, so no alternative can be selected in advance with confidence; the proposed correction has uniformly small regret. Second, its error is governed by a single input, the relative risk, whose effect is monotone by Proposition~\ref{prop:beta} and can be examined by varying the hazard ratio, as I do in Section~\ref{sec:app}.

%=====================================================================
\section{Application: older adults across United States states}\label{sec:app}
%=====================================================================

\subsection{Data}

The survey is the 2022 Behavioral Risk Factor Surveillance System \citep{brfss2023}, in which each state draws its own sample of the adult household population; the public file contains 445{,}132 records covering the 50 states, the District of Columbia, Guam, Puerto Rico and the United States Virgin Islands. I analyze two age groups separately: ages 65–69, the first years of retirement and of Medicare eligibility, and ages 70–74. Of the respondents aged 65--74 in the 50 states and the District of Columbia, I retain the 87\,494 who answered at least 18 of the 22 items of a deficit-accumulation frailty index \citep{mitnitski2001,searle2008,theou2023}: 45\,007 aged 65--69 and 42\,487 aged 70--74. The threshold of 18 items corresponds to the convention that a score is not computed for respondents missing more than 20\% of items \citep{theou2023}. The index covers self-rated health, recent days in poor health, ten diagnosed chronic conditions, six functional difficulties, tooth loss and body mass index (Appendix~\ref{app:data}). It contains 22 items, fewer than the 30--40 recommended for a reliable index \citep{searle2008,theou2023}; the constraint is the set of health items available in the survey, and the resulting index should be read as a short-form measure.

Mortality data are the single-year state life tables of the United States Mortality Database \citep{usmdb}. A population is $c=(s,x,g)$, for 51 jurisdictions, two sexes and five ages in each group. Survival from age 20 to the survey averages 0.69 (District of Columbia) to 0.86 (Minnesota) across states at ages 65--69, and 0.63 to 0.80 at ages 70--74; the ten lowest-survival states average 0.76 and 0.69, and the ten highest-survival states average 0.85 and 0.79. 

\subsection{Calibration}

The survey-weighted 10th and 90th percentiles of the frailty index among respondents aged 65--74 are 0.028 and 0.375. With $\lambda=1.039$ per 0.01, estimated from the 13 cohorts reporting hazard ratios on that scale \citep{kojima2018}, equation \eqref{eq:beta} gives $\hat\beta=1.66$ (95\% interval 1.41 to 1.87): the frailest member of a population was about 5.3 times the cumulative risk of the healthiest between age 20 and the survey, and the squared coefficient of variation of the relative risk is 0.22 (0.16 to 0.28). The largest correction weight is 2.9 times the survey weight at ages 65--69 and 3.7 times at ages 70--74, consistent with the bound in Remark~\ref{rem:weights}, and the smallest Kish effective sample size of a state is 130 and 97, so that no respondent dominates the estimates.

\subsection{Comparison of approaches}

\begin{table}[t]
\centering\small
\caption{Gap in frailty between the ten lowest-survival and ten highest-survival states, and rank correlation of state values with the survey ranking, by approach and age group}\label{tab:app}
\setlength{\tabcolsep}{4pt}
\begin{tabular}{lrrrrrr}
\toprule
 & \multicolumn{3}{c}{Mean} & \multicolumn{3}{c}{Median} \\
Approach & Gap & Change (\%) & Rank corr. & Gap & Change (\%) & Rank corr. \\
\midrule
\multicolumn{7}{l}{\textit{Ages 65--69}} \\
\quad Survey as is & 0.051 &  &  & 0.045 &  &  \\
\quad Reweighting & 0.051 & $-$1 & 0.999 & 0.044 & $-$1 & 0.999 \\
\quad Impute worst value & 0.119 & 132 & 0.913 & 0.087 & 94 & 0.928 \\
\quad Impute frailest, $1-p_c$ share & 0.065 & 27 & 0.989 & 0.078 & 74 & 0.938 \\
\quad Impute frailest, $(1-p_c)/p_c$ share & 0.059 & 15 & 0.988 & 0.067 & 49 & 0.935 \\
\quad Proposed & 0.062 & 20 (16, 23) & 0.992 & 0.059 & 31 (17, 40) & 0.977 \\
\quad Bounds & \multicolumn{3}{l}{$-$0.076 to 0.246; 0 pairs ordered} & \multicolumn{3}{l}{0.018 to 0.113; 369 pairs ordered} \\
\multicolumn{7}{l}{\textit{Ages 70--74}} \\
\quad Survey as is & 0.037 &  &  & 0.038 &  &  \\
\quad Reweighting & 0.036 & $-$1 & 0.997 & 0.037 & $-$1 & 0.995 \\
\quad Impute worst value & 0.112 & 204 & 0.800 & 0.090 & 137 & 0.871 \\
\quad Impute frailest, $1-p_c$ share & 0.045 & 20 & 0.983 & 0.054 & 42 & 0.918 \\
\quad Impute frailest, $(1-p_c)/p_c$ share & 0.035 & $-$6 & 0.990 & 0.035 & $-$8 & 0.949 \\
\quad Proposed & 0.048 & 29 (23, 36) & 0.991 & 0.050 & 31 (15, 48) & 0.971 \\
\quad Bounds & \multicolumn{3}{l}{$-$0.138 to 0.286; 0 pairs ordered} & \multicolumn{3}{l}{$-$0.003 to 0.130; 119 pairs ordered} \\
\bottomrule
\end{tabular}

\smallskip
\parbox{0.97\textwidth}{\footnotesize 95\% joint bootstrap intervals in parentheses (1000 replicates, primary sampling units resampled within strata, the hazard ratio drawn from its sampling distribution). Groups of states are averaged with equal weights. Rank correlations are Spearman correlations between state values under each approach and survey state values. The bounds are those of Proposition~\ref{prop:bounds} and Corollary~\ref{cor:meanbounds}; pairs ordered is the number of the 1275 pairs of states whose bounds do not overlap.}
\end{table}

\begin{figure}[t]
\centering
\includegraphics[width=\textwidth]{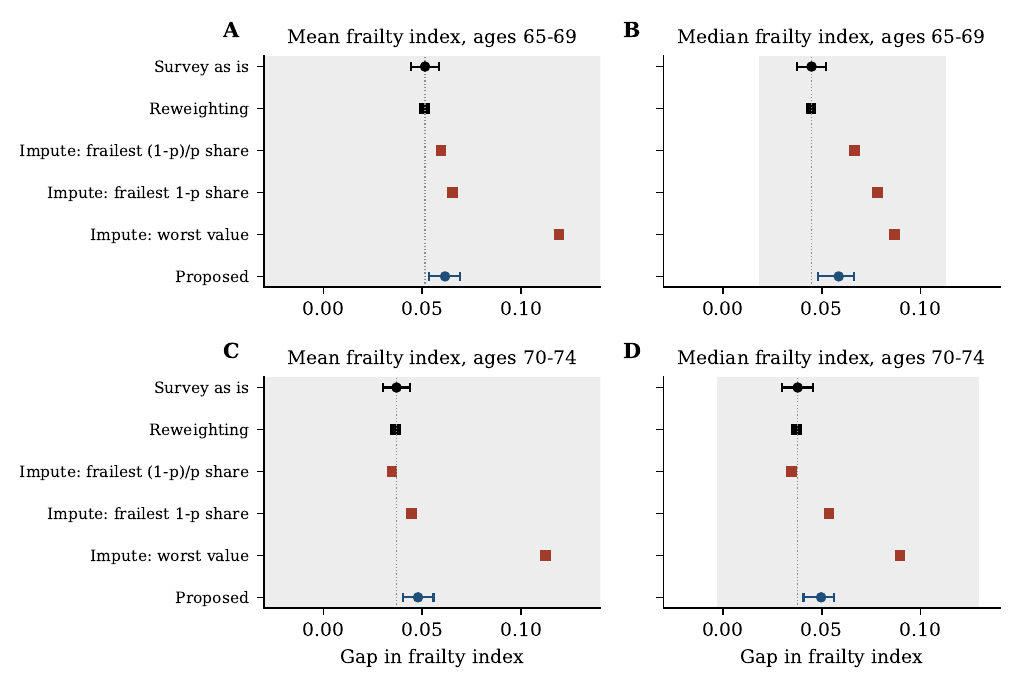}
\caption{Gap in mean (A, C) and median (B, D) frailty between the ten lowest-survival and ten highest-survival states under each approach, at ages 65--69 (A, B) and 70--74 (C, D), with 95\% bootstrap intervals for the survey and the proposed correction. The dotted line marks the survey gap; the shaded region is the identified set of Proposition~\ref{prop:bounds}, which extends beyond the plotted range for the mean (Table~\ref{tab:app}).\\
Alt text: Four dot plots of the gap by approach; the proposed correction lies to the right of the survey and reweighting estimates in every panel, imputation of the worst value lies far to the right, and the two imputations from the frailest survivors disagree with each other.}\label{fig:methods}
\end{figure}

Table~\ref{tab:app} and Figure~\ref{fig:methods} compare the approaches on the gap in mean and median frailty between the ten states with the lowest survival and the ten with the highest. Reweighting changes the estimates by about 1\%, which indicates that differences in the age and sex composition of states account for little of the gap. Imputing the worst value to the dead doubles or triples the gaps and substantially alters the ranking; as noted in Proposition~\ref{prop:beta}, this assigns the dead a value that no living respondent attains. The imputations based on the frailest survivors change the gaps by between $-9\%$ and $+74\%$, depending on the rule and the age group: the rule based on the frailest $1-p_c$ share widens them, whereas the equally natural rule based on the frailest $(1-p_c)/p_c$ share widens them less at ages 65--69 and narrows them at ages 70--74. Both variants appear in \citet{petrie2011}, and the data cannot discriminate between them.

The bounds order none of the 1275 pairs of states by their means; for medians, where the upper bound is less extreme, they order 369 pairs at ages 65--69 and 119 at ages 70--74, and at ages 65--69 they exclude a zero gap, which is the only conclusion about the gap they support. The widths behind this finding are 0.15 to 0.20 for individual state means, exceeding the entire range of survey means across states, so the optimistic and pessimistic rankings constructed from these bounds as in \citet{boussim2026} do not separate any pair. Replacing $\bar y=1$ by the support restriction $\bar y^{*}=0.7$ discussed in Proposition~\ref{prop:beta} shortens the intervals by roughly a factor of three but does not change this conclusion for the gap; it is a sensitivity analysis, not a sharpening of the identified set.

The proposed correction raises mean frailty in every state, by 8\% on average at ages 65--69 and 11\% at ages 70--74, and by more where survival was lower: the correlation between a state's correction to the mean and its survival is $-0.94$ and $-0.88$, consistent with Proposition~\ref{prop:gradient}. It widens the gap in the mean by 20\% (95\% interval 16\% to 23\%) at ages 65--69 and by 29\% (23\% to 36\%) at ages 70--74, and the gap in the median by 31\% (17\% to 40\%) and 31\% (15\% to 48\%). These magnitudes are larger than, but of the same order as, the linked-data estimate of \citet{baeten2013}, who widens the health gap between income quartiles by at most about 13\% over a seven-year horizon; the difference is consistent with the much longer period of selection accumulated here. Selection is stronger at older ages, where a larger share of each cohort has died, and the correction to the mean is correspondingly larger at ages 70--74; for the median, which moves in steps of the discrete index, the two age groups are not distinguishable. Standardising all states to a common age--sex composition changes these figures by at most 6 percentage points, so the widening is attributable to selection within cohorts.

Widening gaps need not reorder states, and under the proposed correction the ordering is largely preserved. The rank correlation with the survey ranking is 0.99 for the mean and 0.97 to 0.98 for the median in both age groups, and four of the five frailest and four or five of the five least frail states are the same before and after correction. Of the 1275 pairs of states, 33 and 43 change order for the mean and 62 and 65 for the median, where ties in the discrete index are resolved more easily. The number of pairs whose means differ at the 5\% level, without adjustment for multiplicity, rises from 671 to 704 at ages 65--69 and from 564 to 619 at ages 70--74, because the correction separates high- and low-mortality states. Appendix~\ref{app:states} reports every state.

\subsection{Sensitivity to the hazard ratio}

\begin{figure}[t]
\centering
\includegraphics[width=0.85\textwidth]{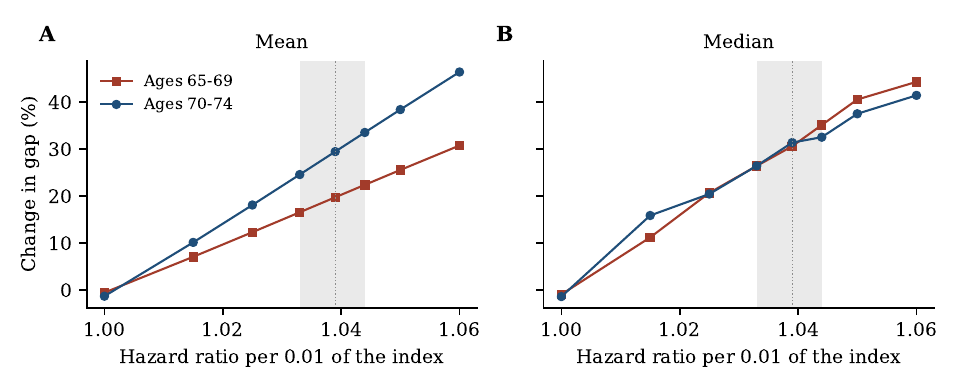}
\caption{Change in the gap in mean (A) and median (B) frailty between the ten lowest-survival and ten highest-survival states, as a function of the hazard ratio per 0.01 of the frailty index, at ages 65--69 and 70--74. The shaded band is the published 95\% confidence interval and the dotted line its point estimate.\\
Alt text: Two line plots in which the change in the gap rises with the hazard ratio, from zero at a hazard ratio of 1 to between 31\% and 46\% at 1.06; the line for ages 70--74 lies above that for 65--69 for the mean.}\label{fig:sens}
\end{figure}

The correction depends on one external estimate, and Figure~\ref{fig:sens} reports how the widening varies with it. Over the published 95\% interval, 1.033 to 1.044, the gap in the mean widens by 17\% to 22\% at ages 65--69 and by 25\% to 34\% at ages 70--74. The published hazard ratio is estimated from cohorts followed for a few years, and the meta-regression of \citet{kojima2018} reports larger hazard ratios in cohorts with shorter follow-up, so the value relevant to five decades of selection is more likely below than above the published estimate. Even at 1.015 per 0.01, less than 40\% of the published value on the log scale, the gap in the mean widens by 7\% and 10\%. The simulation of Section~\ref{sec:sim} bounds the cost of such an error: when true selection is a quarter weaker than published, the correction overstates the gap by at most 9 thousandths of the index, about a third of its value, and remains more accurate than the uncorrected survey in every mortality design. A widening of the gap between high- and low-mortality states, larger at older ages, is therefore robust to the calibration; its magnitude is not, and the published hazard ratio is more likely to overstate than to understate it.

%=====================================================================
\section{Conclusion}\label{sec:discussion}
%=====================================================================

Survey-based comparisons of health across populations with different mortality compare differently selected samples. In the simulations, ignoring selection or reweighting only to population composition understated the difference between high- and low-mortality populations by a quarter to four-fifths; imputing the worst health to the dead overstated it several-fold; imputing the health of the frailest survivors produced errors that changed sign with mortality and depended on which of two equally established rules is adopted; and bounds assuming only that worse health does not raise survival never determined the sign of the difference. The proposed correction had about half the average error of the best alternative across configurations that varied mortality and the strength, shape and functional form of selection, and its maximum regret was 5.9 for means and 7.5 for medians, against at least 20 for every alternative. It requires no linked data and rests on one restriction, stated in terms of the object that selection by death requires: survival to the survey, averaged over individuals at the same position in their population's health distribution, depends on that position through a function common to the populations, with populations differing only in a level determined by their life tables. The restriction allows risk to vary over the life course for reasons unrelated to later health, and the selection model is invariant to differences across populations in how health is measured or reported. The single unknown function is the object estimated by cohort studies of mortality, and its calibration is the main source of uncertainty, which I propagate and examine.

For United States states, the correction leaves the ranking of frailty among people in their late sixties and early seventies almost unchanged, but indicates that survey-based comparisons understated the gap between high- and low-mortality states by 20\% to 31\% at ages 65--69 and by about 30\% at ages 70--74, and by less if the published hazard ratio does not apply over the horizons involved.

The method applies to any comparison of distributions across regions or countries with a measure of the selected share and an outcome whose association with selection has been estimated. Where surveys are linked to subsequent deaths, the common relative risk can be estimated and tested in the populations compared rather than imported, which is the natural next step.

\section*{Data availability}

The survey data are publicly available from the Centers for Disease Control and Prevention (2022 Behavioral Risk Factor Surveillance System, November 2023 release). State life tables are openly available from the United States Mortality Database, hosted on Harvard Dataverse and documented at \url{https://usa.demog.berkeley.edu/mortality/}.

\section*{Conflict of interest}

None declared.

\section*{Acknowledgements}

During the preparation of this work, the author used Claude (Anthropic) to assist with data processing code, numerical computations/ simulations, and drafting of some portions of the text. The author reviewed and edited the content as necessary and takes full responsibility for the content of the publication.

\renewcommand{\bibfont}{\small}
\bibliographystyle{abbrvnat}
\bibliography{refs}

\appendix
\renewcommand{\thesection}{\Alph{section}}

%=====================================================================
\section{Proofs}\label{app:proofs}
%=====================================================================

\begin{proof}[Proof of Proposition~\ref{prop:bounds}]
Since $\pi_c$ is nonincreasing with mean $p_c$, its average over $[0,e]$ is at least $p_c$, so $\int_0^e\pi_c\ge e\,p_c$ and $\tau_c(e)\ge e$. Since $\pi_c\le1$, $\tau_c(e)\le e/p_c$, and $\tau_c(e)\le1$ by definition. Because $h_c$ is nondecreasing, for each $y$ the set $\{e:h_c(e)\le y\}$ is an interval with right endpoint $F_c(y)$, up to the endpoint itself, so that
\[
F_c^R(y)=p_c^{-1}\int_0^{F_c(y)}\pi_c(u)\,\dd u=\tau_c\{F_c(y)\},
\]
and the rank bounds give $F_c(y)\le F_c^R(y)\le\min\{1,F_c(y)/p_c\}$, that is, $F_c(y)\ge p_cF_c^R(y)$. The inequality $F_c^R\ge F_c$ implies $Q_c^R(u)\le Q_c(u)$ for all $u$. For $u<p_c$, $F_c\ge p_cF_c^R$ implies $\{y:F_c^R(y)\ge u/p_c\}\subseteq\{y:F_c(y)\ge u\}$, and taking infima gives $Q_c(u)\le Q_c^R(u/p_c)$. For $u\ge p_c$ the only available upper bound is $\bar y$, since survivors may contain no member of rank above $p_c$.

Sharpness: $\pi_c\equiv p_c$ gives $\tau_c(e)=e$ and $F_c=F_c^R$, attaining both lower bounds. The profile $\pi_c(e)=1\{e\le p_c\}$ gives $\tau_c(e)=\min(e/p_c,1)$; combined with $h_c(e)=Q_c^R(e/p_c)$ for $e\le p_c$ and $h_c(e)=\bar y$ for $e>p_c$, it reproduces the observed $F_c^R$ and yields $Q_c(u)=Q_c^R(u/p_c)$ for $u<p_c$ and $Q_c(u)=\bar y$ for $u\ge p_c$, attaining both upper bounds. Strictly positive profiles equal to 1 on $[0,p_c-\delta]$ and to $\delta/(1-p_c+\delta)$ above converge to this configuration as $\delta\downarrow0$.
\end{proof}

\begin{proof}[Proof of Corollary~\ref{cor:meanbounds}]
Integrating the quantile bounds of Proposition~\ref{prop:bounds},
\[
\E(Y\mid c)=\int_0^1Q_c(u)\,\dd u\le\int_0^{p_c}Q_c^R(u/p_c)\,\dd u+(1-p_c)\bar y
=p_c\,\E(Y\mid c,R=1)+(1-p_c)\bar y,
\]
and $\E(Y\mid c)\ge\int_0^1Q_c^R(u)\,\dd u=\E(Y\mid c,R=1)$. Both are attained by the configurations in the proof of Proposition~\ref{prop:bounds}. Without monotonicity, the sharp lower bound places the dead at $\underline y$ and the sharp upper bound is unchanged, which gives the final statement. The width of the interval is $(1-p_c)\{\bar y-\E(Y\mid c,R=1)\}$, and replacing $\bar y$ by any valid upper bound $\bar y^{*}$ on the support of the latent distribution changes the width proportionally.
\end{proof}

\begin{proof}[Proof of Theorem~\ref{thm:correction}]
Let $G(H)=\int_0^1\exp\{-\varphi(e)H\}\,\dd e$. By dominated convergence $G$ is continuous, $G(0)=1$, and $G(H)\to0$ as $H\to\infty$ because $\varphi>0$ almost everywhere. Moreover $G'(H)=-\int_0^1\varphi(e)\exp\{-\varphi(e)H\}\,\dd e<0$, since $\varphi\ge0$ integrates to one. Hence $G$ is a strictly decreasing bijection from $(0,\infty)$ onto $(0,1)$ and \eqref{eq:level} has a unique solution $H_c$ for $0<p_c<1$. Then $\pi_c=\exp\{-\varphi H_c\}>0$, so $\tau_c$ is continuous and strictly increasing from $[0,1]$ onto $[0,1]$ and $\tau_c^{-1}$ is well defined. As shown in the proof of Proposition~\ref{prop:bounds}, $F_c^R(y)=\tau_c\{F_c(y)\}$ for every $y$, whether or not $h_c$ is continuous or strictly increasing; applying $\tau_c^{-1}$ gives the first identity in \eqref{eq:quantile}. For the second, $\E\{Y/\pi_c(\eps)\mid c,R=1\}=\int_0^1\{h_c(e)/\pi_c(e)\}\{\pi_c(e)/p_c\}\,\dd e=p_c^{-1}\E(Y\mid c)$.
\end{proof}

\begin{proof}[Proof of Proposition~\ref{prop:gradient}]
Write $\tau(e;H)=\int_0^ee^{-\varphi(u)H}\dd u\big/\int_0^1e^{-\varphi(u)H}\dd u$. Then
\[
\frac{\partial\log\tau(e;H)}{\partial H}=\E_H\{\varphi\}-\E_H\{\varphi\mid\eps\le e\},
\]
where $\E_H$ denotes expectation under the survivor rank density proportional to $e^{-\varphi(u)H}$, which is positive on $[0,1]$. Because $\varphi$ is nondecreasing and not almost everywhere constant, its weighted mean over $[0,e]$ is strictly smaller than its weighted mean over $[0,1]$ for $e\in(0,1)$: the weighted mean over $[0,e]$ does not exceed that over $(e,1]$, and the two differ strictly whenever $\varphi$ is non-constant on either piece. The derivative is therefore positive, so $\tau(e;H)$ is strictly increasing in $H$. Since $H_c$ is strictly decreasing in $p_c$ by Theorem~\ref{thm:correction}, $\tau_c(e)$ is strictly decreasing in $p_c$. The statement about corrected quantiles follows from $Q_c(u)=Q_c^R\{\tau_c(u)\}$ and monotonicity of $Q_c^R$.
\end{proof}

\begin{proof}[Proof of Proposition~\ref{prop:beta}]
Write $\pi_\beta(e)=\exp\{-a_\beta e^{\beta e}\}$ with $a_\beta=H_\beta\beta/(e^\beta-1)>0$ for $\beta>0$ and $a_0=H_0$, and let $f_\beta=\pi_\beta/p$ be the survivor rank density.

(i) Let $\beta'>\beta\ge0$ and $g(u)=a_{\beta'}e^{\beta'u}-a_\beta e^{\beta u}=e^{\beta u}\{a_{\beta'}e^{(\beta'-\beta)u}-a_\beta\}$. The term in braces is strictly increasing, so $g$ has at most one sign change, from negative to positive. Since $\int_0^1f_{\beta'}=\int_0^1f_\beta=1$, $g$ cannot be positive everywhere, so it changes sign exactly once. Hence $f_{\beta'}-f_\beta=f_\beta(e^{-g}-1)$ is nonnegative to the left of the crossing and nonpositive to the right, and $\int_0^e(f_{\beta'}-f_\beta)\ge0$ for every $e$, that is, $\tau_{\beta'}(e)\ge\tau_\beta(e)$. Since $Q_c(u)=Q_c^R\{\tau_\beta(u)\}$ and $Q_c^R$ is nondecreasing, corrected quantiles and the corrected mean are nondecreasing in $\beta$.

(ii) At $\beta=0$, $\varphi_0\equiv1$, so $\pi_0\equiv e^{-H_0}=p$ and $\tau_0(e)=e$; \eqref{eq:weights} reduces to $v_{ci}/p$.

(iii) Let $u_\beta=\beta^{-1}\log(\log2/a_\beta)$ be the rank at which $\pi_\beta=1/2$, so that $\pi_\beta(e)=\exp\{-\log2\,e^{\beta(e-u_\beta)}\}$. Substituting $s=\beta(e-u_\beta)$ in \eqref{eq:level},
\[
p=u_\beta+\frac1\beta\int_{-\beta u_\beta}^{\beta(1-u_\beta)}\bigl[F(s)-1\{s<0\}\bigr]\,\dd s,
\qquad F(s)=\exp\{-\log2\,e^{s}\}.
\]
Since $C=\int_{\mathbb R}|F(s)-1\{s<0\}|\,\dd s<\infty$, $|p-u_\beta|\le C/\beta\to0$. For $e<p$, $\beta(e-u_\beta)\to-\infty$ and $\pi_\beta(e)\to1$; for $e>p$, $\pi_\beta(e)\to0$. Dominated convergence gives $\tau_\beta(e)\to\min(e/p,1)$. By (i) the convergence is monotone from below, so $Q_c^R\{\tau_\beta(u)\}$ increases to $Q_c^R\{\min(u/p,1)-\}$, which equals $Q_c^R\{\min(u/p,1)\}$ at continuity points of $Q_c^R$. Monotone convergence then gives, for bounded $Y$,
\[
\int_0^1Q_c^R\{\tau_\beta(u)\}\,\dd u\;\longrightarrow\;\int_0^{p}Q_c^R(u/p)\,\dd u+(1-p)Q_c^R(1)
=p\,\E(Y\mid R=1)+(1-p)Q_c^R(1).\qedhere
\]
\end{proof}

\begin{proof}[Proof of Proposition~\ref{prop:consistency}]
Write $H(\beta)$ for the solution of \eqref{eq:level} and $\tau(e;\beta)=p_c^{-1}\int_0^e\exp\{-\varphi_\beta(u)H(\beta)\}\,\dd u$. The map $(u,\beta)\mapsto \varphi_\beta(u)$ is continuous and bounded on $[0,1]\times K$, with $\varphi_0\equiv1$, and $\varphi_\beta>0$. The function $(H,\beta)\mapsto\int_0^1\exp\{-\varphi_\beta(u)H\}\,\dd u-p_c$ is continuously differentiable with derivative $-\int_0^1\varphi_\beta(u)\exp\{-\varphi_\beta(u)H\}\,\dd u<0$ in $H$, so $H(\beta)$ is continuous by the implicit function theorem, and $\tau$ is jointly continuous on $[0,1]\times K$ by dominated convergence. For each $\beta$, $\tau(\cdot;\beta)$ is a strictly increasing bijection of $[0,1]$. If $(u_n,\beta_n)\to(u,\beta)$ and $e_n=\tau^{-1}(u_n;\beta_n)$, compactness of $[0,1]$ and joint continuity imply that every limit point $e^*$ of $\{e_n\}$ satisfies $\tau(e^*;\beta)=u$, so $e^*=\tau^{-1}(u;\beta)$ and $e_n\to\tau^{-1}(u;\beta)$. Hence $\tau^{-1}$ is jointly continuous, and uniformly continuous on $[0,1]\times K$. Therefore
\[
\sup_y|\hat F_c(y)-F_c(y)|\le\sup_{u\in[0,1]}|\tau^{-1}(u;\hat\beta)-\tau^{-1}(u;\beta)|
+\sup_y|\tau^{-1}\{\hat F^R_c(y);\beta\}-\tau^{-1}\{F^R_c(y);\beta\}| ,
\]
where both terms converge to zero in probability: the first by uniform continuity, $\hat\beta\in K$ and $\hat\beta\to\beta$; the second by uniform continuity of $\tau^{-1}(\cdot;\beta)$ and $\sup_y|\hat F^R_c-F^R_c|\to0$. If $0\le Y\le\bar y$, then $\E(Y)=\int_0^{\bar y}\{1-F_c(y)\}\,\dd y$, so the corrected mean differs from its target by at most $\bar y\sup_y|\hat F_c-F_c|$. Uniform convergence of distribution functions implies convergence of quantiles at every continuity point of the limiting quantile function.
\end{proof}

%=====================================================================
\section{Data construction}\label{app:data}
%=====================================================================

\textit{Frailty index.} The index averages 22 deficits scored between 0 and 1: self-rated general health (0, 0.25, 0.5, 0.75, 1 from excellent to poor); days in the last 30 with poor physical health, poor mental health and activity limitation, divided by 30; ever-diagnosed heart attack, coronary heart disease, stroke, asthma, cancer other than skin cancer, chronic obstructive pulmonary disease, depression, kidney disease, arthritis and diabetes (prediabetes 0.5); serious difficulty hearing, seeing, concentrating or remembering, walking, dressing and doing errands alone; teeth lost (1/3, 2/3, 1 for 1--5, 6 or more, all); and an underweight or obese body mass index. Of 90\,922 respondents aged 65--74 with positive weights, 87\,494 answered at least 18 items, the threshold corresponding to the rule that a score is not computed when more than 20\% of items are missing \citep{theou2023}; the index takes 2456 distinct values. Items are drawn from survey modules whose availability differs across states, so item-level missingness exceeds the 5\% guideline of \citet{theou2023} for some items; the 18-item rule limits the consequences for individual scores but does not eliminate them.

\textit{Survival.} For the survey populations, $\hat p_c$ chains the death probabilities of state $s$ and sex $x$ along the cohort's lifetime, from the single-year, sex-specific tables of the United States Mortality Database for 1968--2021: the cohort aged 74 in 2022 turned 20 in 1968, and the cohort aged 65 in 1977. Three features of the source qualify the treatment of $\hat p_c$ as known. Tables for 2020--2023 are flagged as preliminary because the underlying post-censal population estimates are provisional, which affects the final two years of every chain. Death counts for years before 1970 refer to the \emph{de facto} population and include non-residents, whereas from 1970 only residents are counted, so the first two years of the oldest cohorts' chains are not on the same basis as the rest. Single-year-of-age population estimates for the 1970s were obtained by distributing five-year age groups, so single-age probabilities in that decade are partly smoothed. These features affect the level of $\hat p_c$ marginally and are not propagated in the bootstrap. The 10th and 90th percentiles of the index used in \eqref{eq:beta} are computed once from all respondents aged 65--74, so that both age groups share the same relative risk.

%=====================================================================
\section{State-level results}\label{app:states}
%=====================================================================

\begin{figure}[!htbp]
\centering
\includegraphics[width=0.9\textwidth,height=0.62\textheight,keepaspectratio]{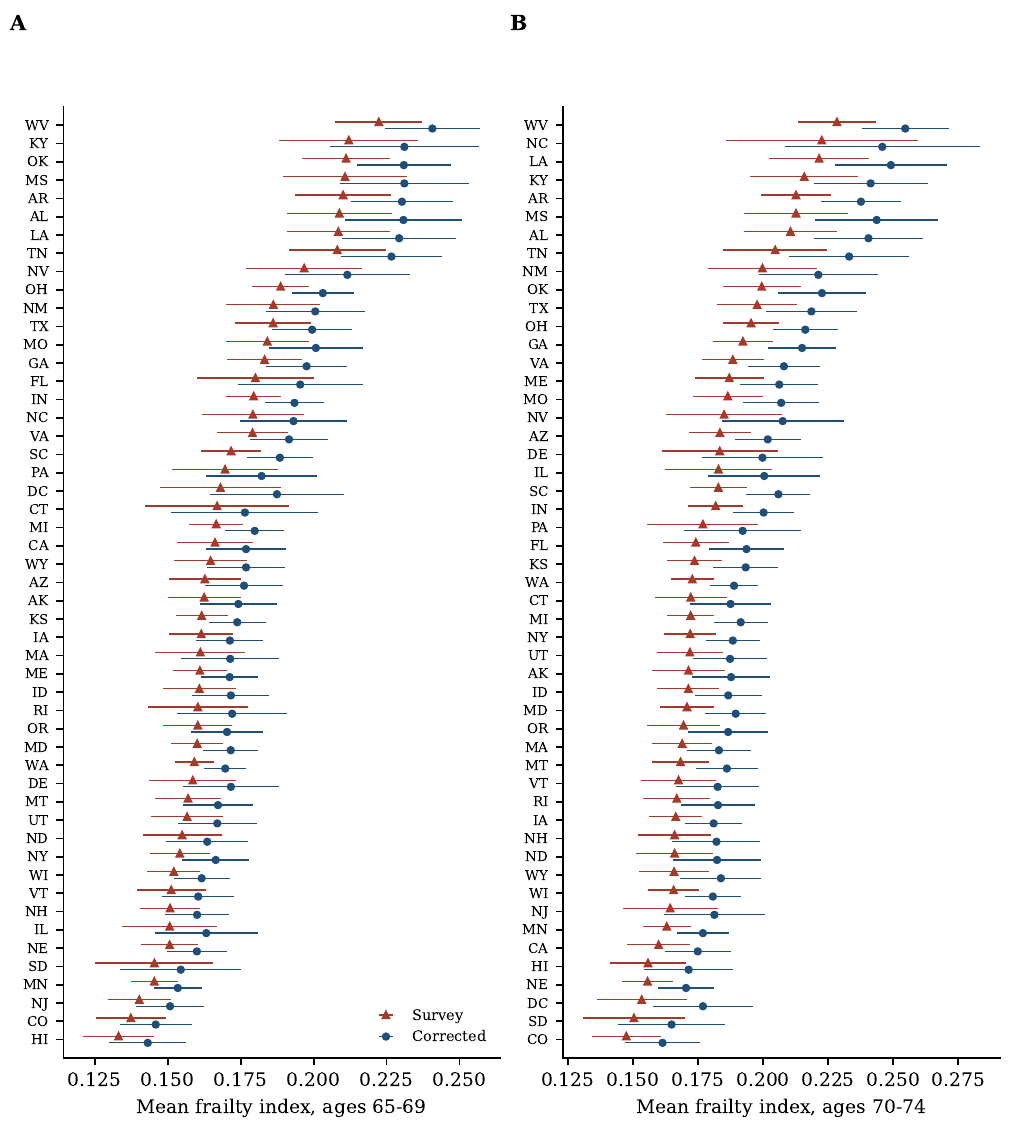}
\caption{Mean frailty index by state at ages 65--69 (A) and 70--74 (B): survey-based (triangles) and corrected (circles), with 95\% bootstrap intervals; states are ordered by the survey-based value.\\
Alt text: Two dot plots listing 51 states, each with a survey-based and a corrected estimate; corrected values lie to the right of survey values for every state, more so at ages 70--74.}\label{fig:states}
\end{figure}

\end{document}